\documentclass[conference]{IEEEtran}
\IEEEoverridecommandlockouts

\usepackage{cite}
\usepackage{amsmath,amssymb,amsfonts}
\usepackage{graphicx}
\usepackage{textcomp}
\usepackage{xcolor}
\usepackage{booktabs}
\usepackage{placeins}
\usepackage[hidelinks]{hyperref}

\begin{document}

\title{Latent Quantization and Entropy Coding
for CSI Feedback in Time-Varying
Massive MIMO
}

\author{
\IEEEauthorblockN{
Efstathios Chatziloizos\textsuperscript{*\dag},
Konstantinos Vandikas\textsuperscript{*},
Aneta Vulgarakis Feljan\textsuperscript{*},\\
Zheng Chen\textsuperscript{\dag}, and
Nikolaos Pappas\textsuperscript{\dag}}
\IEEEauthorblockA{
\textsuperscript{*}Ericsson Research, Stockholm, Sweden\\
\textsuperscript{\dag}Link\"oping University, Link\"oping, Sweden\\
Email: \{efstathios.chatziloizos, konstantinos.vandikas,
aneta.vulgarakis\}@ericsson.com,\\
\{efstathios.chatziloizos, zheng.chen, nikolaos.pappas\}@liu.se}
\thanks{This work was supported by Ericsson Research and the
Wallenberg AI, Autonomous Systems, and Software Program (WASP)
funded by the Knut and Alice Wallenberg Foundation.
The work of N.~Pappas has been supported in part by ELLIIT
and the European Union (6G-LEADER, 101192080).}
}

\maketitle

\begin{abstract}
We study digital channel state information feedback for
time-varying wireless channels using the $k$-memory Markov variational
autoencoder. The framework combines latent quantization
with fixed-length packing or Huffman coding to form independently
decodable reports. We compare post-training quantization (PTQ)
and quantization-aware training (QAT), accounting for decoder
context, quantizer metadata, framing, and padding. Simulations
show that 8-bit PTQ incurs at most a 0.18\,dB normalized mean
squared error (NMSE) loss relative to the 32-bit
floating-point latent baselines. At the same fixed-length feedback rate, QAT achieves 0.87–0.95\,dB lower NMSE than PTQ at 6 bits per coefficient, but higher mean NMSE at 2–3 bits per coefficient.
Huffman coding reduces mean report length at larger latent
dimensions, but its framing overhead eliminates savings at
the smallest dimension.
\end{abstract}

\section{Introduction}
\label{sec:introduction}

In massive multiple-input multiple-output (MIMO) systems, accurate channel state information (CSI) at the base station (BS) enables effective precoding, which is critical for achieving high beamforming and spatial multiplexing gains. In frequency-division duplex (FDD) operation, the user equipment
(UE) estimates the downlink channel from pilot signals and feeds back a
representation of the CSI over the uplink. The resulting overhead grows
with the number of BS antennas~\cite{kim2025}. A central challenge is to
convey sufficient channel information for accurate reconstruction at the
BS under limited feedback resources. Learned encoder--decoder methods,
such as CsiNet~\cite{wen2018}, address this task by mapping CSI to a
compact latent representation. CsiNet-LSTM~\cite{wang2019} further exploits temporal correlation
between successive channel snapshots to improve CSI reconstruction.

Reducing feedback overhead involves decreasing either the number of transmitted coefficients or the number of bits used to represent them. However, a smaller latent dimension does not guarantee a less costly CSI report, since precision and metadata also contribute to feedback cost. Low-precision quantization reduces the feedback rate but incurs reconstruction distortion, while the framing overhead of lossless coding can diminish or even eliminate its compression gains for short CSI reports. Prior work has studied quantization for low-rate CSI
feedback~\cite{liang2024} and combined latent quantization with
entropy coding~\cite{mashhadi2021,park2025}. 
Temporal modeling improves CSI reconstruction by exploiting correlation across successive channel snapshots, but requires shared temporal context between the encoder and decoder, which must be maintained under digital feedback constraints.

In this paper, we propose a digital CSI feedback framework based
on the $k$-memory Markov variational autoencoder ($k$-MMVAE)
adapted to CSI compression in our previous work~\cite{spawc}. The UE encodes a window of historical CSI observations into quantized latent representations, from which the BS reconstructs the most recent CSI snapshot. We consider uniform affine quantization under two schemes: post-training quantization (PTQ) and quantization-aware training (QAT). In PTQ, the pretrained model is kept unchanged and quantization is applied directly to its latent representations. In QAT, the model is fine-tuned with latent quantization incorporated into the forward pass, allowing it to adapt to quantization-induced distortion. Both schemes employ identical feedback-report formats using either fixed-length packing or Huffman coding~\cite{huffman1952}, while all network weights remain in floating point.

The contribution is an extension of temporal CSI compression
from a latent-scalar cost proxy to independently decodable
digital reports. We compare latent dimensions, precisions,
and training procedures using total report length, including
context latents, quantizer parameters, framing, and padding.
This quantifies the accuracy--feedback tradeoff and identifies
the least costly tested configurations meeting selected mean
\mbox{NMSE} targets. The results identify
when preserving coefficient precision is more effective than
increasing latent dimension at the same feedback budget, and
when coding overhead eliminates Huffman savings.

\section{System Model}
\label{sec:system}

\begin{figure}[t]
    \centering
    \includegraphics[width=0.85\columnwidth]{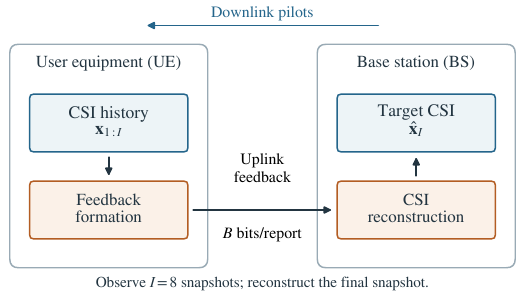}
    \caption{FDD CSI feedback system. The UE encodes the observed CSI
    history into a digital feedback report, and the BS reconstructs the
    final snapshot. Each independent report carries all latent vectors
    required by the decoder.}
    \label{fig:system}
\end{figure}

We consider an FDD system in which a BS with $R$ antennas
communicates with a single-antenna UE. The downlink channel at snapshot $i$ is denoted by
$\mathbf{h}_i\in\mathbb{C}^{R}$. For neural processing, its real and
imaginary components are stacked as
\begin{equation}
    \mathbf{x}_i =
    \big[\Re\{\mathbf{h}_i\}^{\mathsf T},
         \Im\{\mathbf{h}_i\}^{\mathsf T}\big]^{\mathsf T}
    \in\mathbb{R}^{2R}.
    \label{eq:csi_representation}
\end{equation}
The UE observes a window
$\mathbf{x}_{1:I}=(\mathbf{x}_1,\ldots,\mathbf{x}_I)$ of $I$ consecutive historical
snapshots. As illustrated in Fig.~\ref{fig:system}, this history is used
to construct an uplink feedback report from which the BS reconstructs
the final snapshot $\mathbf{x}_I$. We assume that the CSI observations
contain no additional estimation noise and that feedback bits are
received without errors, thereby isolating the distortion introduced
by compression.

Let $Z$ denote the dimension of each latent vector and $k$ the number
of preceding latent vectors used by the decoder. Each report contains
the final $k+1$ latent vectors, corresponding to
$M=(k+1)Z$ real-valued coefficients before quantization. We consider
$I=8$ and $k=3$, so that $M=4Z$. Reports are encoded independently:
the complete latent window is included in each report, without
assuming that past latents are already available at the BS.

For a reconstructed snapshot $\hat{\mathbf{x}}_I$, the per-report
normalized mean squared error (NMSE) is
\begin{equation}
    d_I = \frac{\|\mathbf{x}_I-\hat{\mathbf{x}}_I\|_2^2}
                     {\|\mathbf{x}_I\|_2^2},
    \qquad d_{I,\mathrm{dB}}=10\log_{10}d_I.
    \label{eq:report_nmse}
\end{equation}
We assess reconstruction accuracy jointly with the total number $B$
of feedback bits per report, including the metadata and framing
required by the chosen representation.

\section{Proposed CSI Feedback Framework}
\label{sec:framework}

\begin{figure*}[t]
    \centering
    \includegraphics[width=0.85\textwidth]{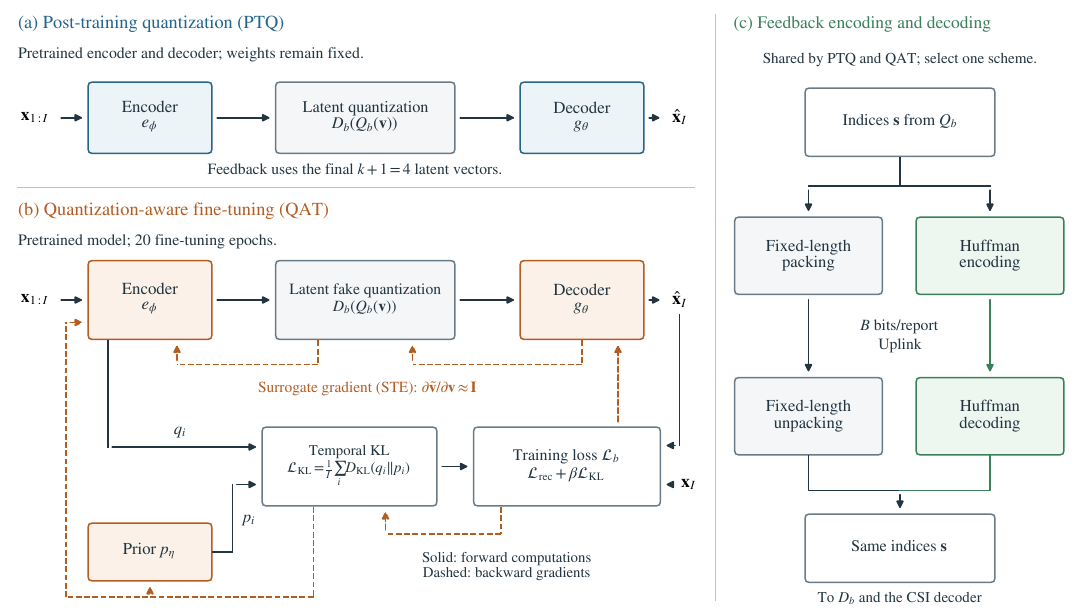}
    \caption{Proposed CSI feedback framework. (a) PTQ retains the
    pretrained weights. (b) QAT fine-tunes the model with latent fake
    quantization: the forward pass uses $D_b(Q_b(\mathbf{v}))$, while
    the straight-through estimator (STE) supplies an identity surrogate
    gradient in the backward pass. Reconstruction and temporal KL
    terms contribute separately to the training loss. Solid arrows
    show forward computations; dashed arrows show backward gradients.
    (c) Feedback encoding and decoding, shared by PTQ and QAT.
    Fixed-length packing and Huffman coding both recover the same
    indices for dequantization at the BS.}
    \label{fig:framework}
\end{figure*}

The proposed framework combines the temporally structured
$k$-MMVAE representation,
introduced for time-varying channel estimation in~\cite{bock2023}
and adapted to CSI compression in~\cite{spawc}, with latent
quantization and two feedback encoding schemes: fixed-length packing
and Huffman coding.
Figure~\ref{fig:framework} contrasts PTQ with QAT and shows the coding stage
shared by both schemes. Here, PTQ and QAT refer to quantization of
the transmitted latent representation. QAT is implemented by
fine-tuning the pretrained model; network weights and neural
computations remain in floating point.

The encoder infers a latent vector $\mathbf{z}_i\in\mathbb{R}^{Z}$
from the current observation window and the preceding latent,
\begin{equation}
    q_i \triangleq
    q_\phi(\mathbf{z}_i\mid\mathbf{z}_{i-1},\mathbf{x}_{i-k:i}),
    \label{eq:posterior}
\end{equation}
where $q_i$ is a diagonal Gaussian distribution parameterized by the
encoder. The first latent has the standard normal prior
$p_1=\mathcal{N}(\mathbf{0},\mathbf{I}_Z)$; subsequent latents use a
learned Gaussian Markov prior
$p_i=p_\eta(\mathbf{z}_i\mid\mathbf{z}_{i-1})$.
We initialize $\mathbf{z}_0=\mathbf{0}$ and zero-pad unavailable
observations at the beginning of the history. Latents are sampled
sequentially from~\eqref{eq:posterior} using the reparameterization
trick~\cite{kingma2014}.

After inferring the full latent sequence, the UE forms
\begin{equation}
    \mathbf{v}=
    [\mathbf{z}_{I-k}^{\mathsf T},\ldots,
     \mathbf{z}_I^{\mathsf T}]^{\mathsf T}\in\mathbb{R}^{M}.
    \label{eq:transmitted_window}
\end{equation}
Quantization is applied to this transmitted window after latent
inference. The BS recovers its represented values
$\tilde{\mathbf{v}}$ and reconstructs the target through
$\hat{\mathbf{x}}_I=g_\theta(\tilde{\mathbf{v}})$.

\subsection{Latent Quantization}

We use uniform affine min--max quantization~\cite{liu2024kivi}
with $b$ bits per coefficient.
The quantizer range is determined separately for each report from all
$M$ transmitted coefficients. Let $L_b=2^b-1$. The minimum $a$ and
step size $\Delta$ are
\begin{equation}
    a=\min_j v_j,
    \qquad
    \Delta=\frac{\max\{\max_j v_j-a,\epsilon\}}{L_b},
    \label{eq:quantizer_parameters}
\end{equation}
where $\epsilon=10^{-12}$ prevents a zero step size. The quantization
index and reconstructed coefficient are
\begin{align}
    s_j &= \operatorname{clip}_{[0,L_b]}
    \left(\operatorname{round}\!\left(\frac{v_j-a}{\Delta}\right)\right),
    \label{eq:quantization}\\
    \tilde v_j &= a+\Delta s_j,
    \qquad j=1,\ldots,M.
    \label{eq:dequantization}
\end{align}
Thus, $Q_b$ maps the latent window to integer indices and $D_b$
recovers the represented values using $a$ and $\Delta$. These two
parameters are transmitted in 32-bit floating-point (FP32) format, adding 64 bits to each integer
report.
We also consider FP32 and bfloat16 (BF16) latent representations as reference
formats; neither requires the affine-quantizer parameters.

\subsection{PTQ and QAT}

In PTQ, the encoder and decoder retain their pretrained weights.
Quantization and dequantization are introduced only in the feedback
path, as shown in Fig.~\ref{fig:framework}(a). This permits evaluation
at different bit widths without additional training.

Following the principle of simulating quantization during
training~\cite{jacob2018}, QAT starts from the pretrained model and
performs 20 additional epochs with quantized latents in the forward pass
[Fig.~\ref{fig:framework}(b)]. Its objective combines target
reconstruction with temporal KL regularization,
\begin{equation}
    \mathcal{L}_b = \mathbb{E}\!\left[
    \frac{\|\mathbf{x}_I-\hat{\mathbf{x}}_I\|_2^2}{2R}
    +\frac{\beta}{I}\sum_{i=1}^{I}D_{\mathrm{KL}}(q_i\|p_i)
    \right],
    \label{eq:qat_objective}
\end{equation}
where the first term is the reconstruction loss
$\mathcal{L}_{\mathrm{rec}}$, and the second is the weighted temporal
KL regularization $\beta\mathcal{L}_{\mathrm{KL}}$, with
$\mathcal{L}_{\mathrm{KL}}$ denoting the average KL divergence over
the sequence. The expectation is over training trajectories and
sampled latents, and $\beta$ controls the regularization strength.
The encoder, decoder, and learned prior are updated jointly.

Latent fake quantization reproduces the quantize--dequantize values
using floating-point arithmetic. To propagate gradients through this
operation, we use a straight-through estimator
(STE)~\cite{yin2019}, implemented as
\begin{equation}
    \tilde{\mathbf{v}}_{\mathrm{ST}}
    =\mathbf{v}+\operatorname{sg}\!\left(
    D_b(Q_b(\mathbf{v}))-\mathbf{v}\right),
    \label{eq:straight_through}
\end{equation}
where $\operatorname{sg}(\cdot)$ denotes stop-gradient. The forward
pass therefore uses the dequantized values, whereas the backward
pass uses an identity surrogate derivative with respect to $\mathbf{v}$,
as illustrated in Fig.~\ref{fig:framework}(b).

\begin{table*}[!t]
\centering
\caption{Test NMSE (dB), mean $\pm$ SD over three seeds. Integer rows compare PTQ and QAT (+20 epochs); FP32/BF16 rows compare original and +20-epoch references. $\Delta=$ PTQ $-$ QAT; positive values favor QAT. Bold indicates lower paired integer means, without implying statistical significance.}
\label{tab:accuracy}
\begingroup\footnotesize\setlength{\tabcolsep}{3.6pt}
\begin{tabular*}{\textwidth}{@{\extracolsep{\fill}}lrrrrrrrrr@{}}
\toprule
 & \multicolumn{3}{c}{$Z=16$} & \multicolumn{3}{c}{$Z=32$} & \multicolumn{3}{c}{$Z=64$} \\
\cmidrule(lr){2-4}\cmidrule(lr){5-7}\cmidrule(l){8-10}
Representation & PTQ/ref. & QAT/ref. & $\Delta$ & PTQ/ref. & QAT/ref. & $\Delta$ & PTQ/ref. & QAT/ref. & $\Delta$ \\
\midrule
FP32 reference & $-26.90\pm 0.08$ & $-26.74\pm 0.17$ & --- & $-28.99\pm 0.74$ & $-29.40\pm 0.92$ & --- & $-31.36\pm 0.92$ & $-31.49\pm 0.68$ & --- \\
BF16 & $-26.88\pm 0.08$ & $-26.71\pm 0.16$ & --- & $-28.98\pm 0.74$ & $-29.14\pm 0.92$ & --- & $-31.35\pm 0.92$ & $-31.26\pm 0.68$ & --- \\
\midrule
8-bit & $\mathbf{-26.75}\pm 0.06$ & $-26.47\pm 0.13$ & $-0.28$ & $-28.83\pm 0.73$ & $\mathbf{-28.98}\pm 0.91$ & $+0.15$ & $-31.18\pm 0.89$ & $\mathbf{-31.48}\pm 0.59$ & $+0.30$ \\
6-bit & $-25.03\pm 0.11$ & $\mathbf{-25.90}\pm 0.32$ & $+0.87$ & $-26.98\pm 0.68$ & $\mathbf{-27.90}\pm 0.90$ & $+0.92$ & $-29.16\pm 0.56$ & $\mathbf{-30.11}\pm 0.31$ & $+0.95$ \\
4-bit & $-16.89\pm 0.38$ & $\mathbf{-17.24}\pm 0.47$ & $+0.35$ & $-18.58\pm 0.61$ & $\mathbf{-18.75}\pm 0.90$ & $+0.17$ & $-20.59\pm 0.12$ & $\mathbf{-21.95}\pm 0.20$ & $+1.36$ \\
3-bit & $\mathbf{-10.69}\pm 0.41$ & $-9.43\pm 0.49$ & $-1.26$ & $\mathbf{-12.36}\pm 0.60$ & $-11.24\pm 0.90$ & $-1.12$ & $\mathbf{-14.26}\pm 0.07$ & $-13.36\pm 0.22$ & $-0.90$ \\
2-bit & $\mathbf{-3.55}\pm 0.40$ & $0.90\pm 0.49$ & $-4.45$ & $\mathbf{-5.12}\pm 0.47$ & $-1.29\pm 0.77$ & $-3.83$ & $\mathbf{-6.22}\pm 0.12$ & $-3.91\pm 0.20$ & $-2.31$ \\
\bottomrule
\end{tabular*}\endgroup
\end{table*}

\subsection{Feedback Encoding and Accounting}

We evaluate two feedback encoding schemes: fixed-length packing
and Huffman coding~\cite{huffman1952}, as shown in
Fig.~\ref{fig:framework}(c). Fixed-length packing assigns $b$ bits
to every integer index, whereas Huffman coding assigns variable-length
codewords according to symbol frequencies.
A separate Huffman codebook is constructed for each checkpoint and
representation using training-data symbol counts with a unit
pseudocount for every valid symbol. The codebook is shared by the UE
and BS and remains fixed during testing. The precision and coding
mode are also known at both endpoints.

For the evaluated latent dimensions, $Mb$ is byte-aligned, and the
report lengths with fixed-length packing are
\begin{align}
    B_{\mathrm{FP32}} &= 32M,
    & B_{\mathrm{BF16}} &= 16M,\label{eq:float_bits}\\
    B_{\mathrm{FL}} &= Mb+64.
    \label{eq:fixed_length_bits}
\end{align}
If $\ell(s_j)$ denotes the Huffman code length of index $s_j$, the
integer Huffman report requires
\begin{equation}
    B_{\mathrm{H}}=\sum_{j=1}^{M}\ell(s_j)+64+32+p,
    \label{eq:huffman_bits}
\end{equation}
where 32 bits specify the coded-payload length and
$p\in\{0,\ldots,7\}$ accounts for final-byte padding. Huffman coding
is also applied to the bytes of the FP32 and BF16 representations,
without the 64-bit quantizer metadata. Decoding recovers the exact
transmitted symbols, so entropy coding preserves reconstruction
accuracy for a given model and numerical representation. Its net benefit depends on whether payload savings exceed the additional framing and padding overhead.

Using the FP32 report with the same latent dimension $Z$ as the reference, we compute the compression ratio
and percentage saving as
\begin{equation}
    \mathrm{CR}=\frac{32M}{\overline{B}},
    \qquad
    S=100\left(1-\frac{\overline{B}}{32M}\right),
    \label{eq:feedback_saving}
\end{equation}
where $\overline{B}$ is the mean total report length. These costs
exclude shared model/codebook provisioning and physical- or
link-layer overhead. Huffman coding is performed after model
preparation and is outside the QAT training objective.

\section{Simulation Results}
\label{sec:results}

We use the normalized CSI dataset from~\cite{spawc}, generated
using QuaDRiGa~\cite{jaeckel2014}, with its original splits:
100,000 training, 10,000 validation, and 10,000 test trajectories.
Channels follow the 3GPP~38.901 urban-macrocell model at
$2.1$~GHz. The BS has a 32-element uniform linear array with half-wavelength
spacing; each trajectory contains eight snapshots separated
by $0.5$~ms. The dataset includes mixed LOS/NLOS conditions
and 80\% indoor users; trajectory-level normalization removes
large-scale fading variations.

We evaluate the target-reconstruction $k$-MMVAE with $k=3$,
$Z\in\{16,32,64\}$, and $b\in\{2,3,4,6,8\}$, alongside FP32
and BF16 references. Pretraining follows~\cite{spawc}: Adam with
learning rate $5\times10^{-4}$, batch size 256, and
$\beta=3\times10^{-6}$, for up to 80 epochs with early stopping based on validation loss and a patience of $15$ epochs.
PTQ uses the original checkpoints;
QAT applies the 20-epoch adaptation described in
Section~\ref{sec:framework}.

Evaluation uses sampled latents. Per-report NMSEs in dB are
averaged within batches of up to 256 and then across batches;
Table~\ref{tab:accuracy} reports means and seed standard deviations
over three training seeds. For each checkpoint and representation,
Huffman codebooks are calibrated on the first 10,000 training
trajectories and frozen for testing. Report lengths are averaged
over all 10,000 test trajectories.

\subsection{Reconstruction Accuracy}
\label{sec:accuracy}

Table~\ref{tab:accuracy} shows that the original FP32 mean NMSE
improves from $-26.90$ to $-31.36$\,dB as $Z$ increases from 16 to 64.
BF16 retains this accuracy within $0.02$\,dB for the original
checkpoints. Similarly, 8-bit PTQ incurs only $0.15$--$0.18$\,dB
relative to the corresponding FP32 reference. At 6 bits, the PTQ
penalty increases to $1.87$--$2.20$\,dB, while the 4-bit and lower
representations exhibit substantially larger distortion.

The clearest consistent benefit of QAT occurs at 6 bits. The mean
NMSE improves by $0.87$, $0.92$, and $0.95$\,dB for $Z=16$, 32, and
64, respectively.
At 4 bits, QAT also improves the mean for every $Z$, with the largest
gain of $1.36$\,dB at $Z=64$. The 8-bit differences are smaller and
depend on dimension: QAT improves the means by $0.15$ and $0.30$\,dB
at $Z=32$ and 64, but worsens the mean by $0.28$\,dB at $Z=16$.

At 3 and 2 bits, the tested QAT procedure performs worse than PTQ
for every dimension, by $0.90$--$1.26$ and $2.31$--$4.45$\,dB,
respectively. Thus, adaptation does not recover the accuracy lost
under severe quantization in this setting. These comparisons describe
the complete 20-epoch QAT procedure relative to the original model.

\subsection{Rate--Distortion Tradeoff}
\label{sec:rate_distortion}

\begin{figure}[!tbp]
    \centering
    \includegraphics[width=0.95\columnwidth]{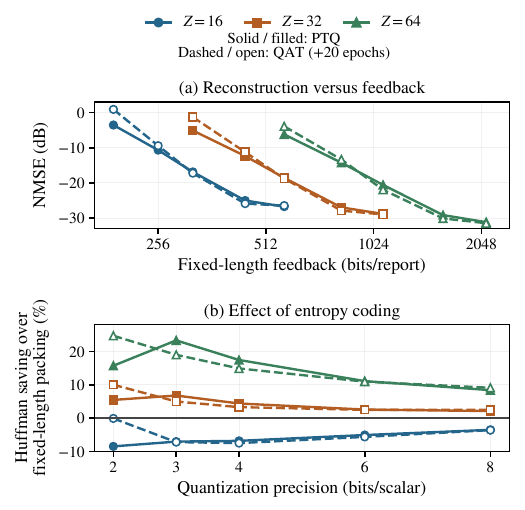}
    \caption{Integer feedback results. (a) NMSE versus total fixed-length
    feedback bits/report, with $b=2,3,4,6,8$ from left to right.
    (b) Net Huffman saving, $100(1-\overline{B}_{\mathrm H}/B_{\mathrm{FL}})$;
    negative values indicate larger reports. Colors denote $Z$;
    solid/filled and dashed/open curves denote PTQ and QAT,
    respectively. Curves show means; Table~\ref{tab:accuracy}
    gives NMSE seed SDs.}
    \label{fig:results}
\end{figure}

Figure~\ref{fig:results}(a) examines the tradeoff between latent dimension and quantization precision under a fixed feedback budget. At 576 bits/report, the
$(Z,b)=(16,8)$, $(32,4)$, and $(64,2)$ configurations have PTQ mean
NMSEs of $-26.75$, $-18.58$, and $-6.22$\,dB, respectively.
QAT preserves this ordering. A similar comparison at 1,088 bits/report gives
$-28.98$\,dB for 8-bit QAT with $Z=32$, versus $-21.95$\,dB for
4-bit QAT with $Z=64$. These results suggest that, under the considered budgets, the benefit of increasing the latent dimension is outweighed by the increasing quantization distortion.

\begin{table}[!t]
\centering
\caption{Minimum mean feedback cost among tested integer configurations
meeting each target mean NMSE $\tau$. FL denotes fixed-length packing
and H Huffman coding. Costs include quantizer metadata, framing,
and padding as applicable.}
\label{tab:feedback}
\begingroup\footnotesize\setlength{\tabcolsep}{3pt}
\begin{tabular*}{\columnwidth}{@{\extracolsep{\fill}}rlccrr@{}}
\toprule
\shortstack{$\tau$\\(dB)} & Method & $(Z,b)$ & Code &
\shortstack{Mean bits\\per report} & \shortstack{Mean NMSE\\(dB)} \\
\midrule
$-10$ & PTQ & $(16,3)$ & FL & 256 & $-10.69$ \\
 & QAT & $(16,4)$ & FL & 320 & $-17.24$ \\
\midrule
$-25$ & PTQ & $(16,6)$ & FL & 448 & $-25.03$ \\
 & QAT & $(16,6)$ & FL & 448 & $-25.90$ \\
\midrule
$-27$ & PTQ & $(32,8)$ & H & 1,065.17 & $-28.83$ \\
 & QAT & $(32,6)$ & H & 811.43 & $-27.90$ \\
\midrule
$-30$ & PTQ & $(64,8)$ & H & 1,935.17 & $-31.18$ \\
 & QAT & $(64,6)$ & H & 1,425.31 & $-30.11$ \\
\bottomrule
\end{tabular*}\endgroup
\end{table}

The 6-bit QAT configurations offer an intermediate operating point.
For example, at $Z=32$, reducing precision from 8 to 6 bits lowers
the report size from 1,088 to 832 bits, a 23.5\% reduction, while
increasing mean NMSE by $1.08$\,dB. Metadata must be included in such
comparisons: at $Z=16$, an 8-bit report requires 576 bits and saves
71.9\% relative to its 2,048-bit FP32 latent reference, rather than
the 75\% suggested by coefficient precision alone.

The reference in~\eqref{eq:feedback_saving} is the same-$Z$ FP32
latent report. Savings relative to this reference do not establish
superiority over direct CSI coding. For example, the 2,112-bit
fixed-length report at $(Z,b)=(64,8)$ exceeds the 2,048 bits needed
to represent the 64 real coefficients of the target CSI in FP32.

For each illustrative target $\tau$, Table~\ref{tab:feedback}
selects the lowest mean report length among tested integer
configurations with mean NMSE $\leq\tau$, separately for PTQ and QAT.
The search covers $Z$, $b$, and both coding schemes. Selection uses
the reported means; individual seeds or reports may exceed the target.
At $-30$\,dB, 6-bit QAT with $Z=64$ and Huffman coding requires
26.3\% fewer average bits than the selected 8-bit PTQ configuration.
PTQ requires fewer bits at the $-10$\,dB target, albeit with
6.55\,dB higher mean NMSE than QAT. Both methods require
448 bits at the $-25$\,dB target, where QAT achieves
0.87\,dB lower mean NMSE.

\subsection{Entropy Coding and Feedback Overhead}
\label{sec:entropy_results}

Figure~\ref{fig:results}(b) shows that Huffman coding benefits
depend on report size. At $Z=16$, it
increases the mean length of every integer representation for both
PTQ and QAT. Even the 2-bit QAT report requires 192.22 bits on
average, slightly above the 192-bit fixed-length report. Here,
payload savings do not cover the additional 32-bit length field
and byte padding.

For $Z=32$ and 64, all evaluated integer configurations instead
yield a positive saving in average length. For example, Huffman coding reduces
the 6-bit QAT report at $Z=64$ from 1,600 to 1,425.31 bits on
average, saving 10.9\% while retaining the $-30.11$\,dB mean NMSE.
For the original floating-point references, Huffman coding saves
5.4\%--6.1\% over FP32 packing and 18.0\%--19.2\% over BF16
packing.

PTQ and QAT have identical fixed-length costs at a given $(Z,b)$.
Their mean Huffman lengths differ by less than 0.8\% at 6 and
8 bits. Larger differences appear at lower precision: 2-bit QAT
reduces the mean Huffman length by 4.8\%--10.7\% relative to PTQ.
However, these smaller reports have worse reconstruction,
as shown in Table~\ref{tab:accuracy}. Entropy-coded rates must
be evaluated jointly with distortion, and fixed-length
packing remains preferable for short integer reports.

\section{Conclusion}
\label{sec:conclusion}

We extended temporal $k$-MMVAE CSI compression to independently
decodable digital reports using latent quantization and lossless
feedback coding. Accounting for context latents, quantizer metadata,
and framing reveals a joint dimension--precision tradeoff. Eight-bit
PTQ preserves the original FP32 accuracy within $0.18$\,dB. Among
the tested integer configurations, QAT meets a mean NMSE target
of $-30$\,dB with 26.3\% fewer feedback bits on average than PTQ. At 2--3 bits, the tested QAT procedure
worsens reconstruction. Huffman coding reduces the mean integer
feedback cost at $Z=32$ and 64, but its overhead eliminates the gain
at $Z=16$. These results support selecting
latent dimension, precision, and coding scheme jointly under a
total feedback budget. Further evaluation should include direct
CSI coding at matched rates and quantizers tailored to lower precision.

\bibliographystyle{IEEEtran}
\bibliography{references}

@article{kim2025,
  author  = {Kim, J. and Choi, J. and Park, J. and Alkhateeb, A. and Lee, N.},
  title   = {{FDD} massive {MIMO}: How to optimally combine {UL} pilot and limited {DL} {CSI} feedback?},
  journal = {IEEE Trans. Wireless Commun.},
  volume  = {24},
  number  = {2},
  pages   = {926--939},
  month   = feb,
  year    = {2025}
}

@article{wen2018,
  author  = {Wen, C.-K. and Shih, W.-T. and Jin, S.},
  title   = {Deep learning for massive {MIMO} {CSI} feedback},
  journal = {IEEE Wireless Commun. Lett.},
  volume  = {7},
  number  = {5},
  pages   = {748--751},
  month   = oct,
  year    = {2018}
}

@article{liang2024,
  author  = {Liang, X. and Jia, Z. and Gu, X. and Zhang, L.},
  title   = {Toward better low-rate deep learning-based {CSI} feedback: A test channel-based approach},
  journal = {IEEE Trans. Wireless Commun.},
  volume  = {23},
  number  = {8},
  pages   = {8773--8786},
  month   = aug,
  year    = {2024}
}

@inproceedings{park2025,
  author    = {Park, B. and Do, H. and Lee, N.},
  title     = {Transformer-based nonlinear transform coding for multi-rate {CSI} compression in {MIMO-OFDM} systems},
  booktitle = {Proc. IEEE Int. Conf. Commun. (ICC)},
  pages     = {2327--2333},
  year      = {2025}
}

@inproceedings{spawc,
  author    = {Chatziloizos, E. and Vandikas, K. and Vulgarakis Feljan, A. and Chen, Z. and Pappas, N.},
title = {Context-aware {Markov} {VAE} for {CSI} compression in wireless systems},
  booktitle = {Proc. IEEE Int. Workshop Signal Process. and Artif. Intell. for Wireless Commun. (SPAWC)},
  address   = {Athens, Greece},
  month     = sep,
  year      = {2026},
  url       = {https://arxiv.org/abs/2606.16607}
}

@article{huffman1952,
  author  = {Huffman, D. A.},
  title   = {A method for the construction of minimum-redundancy codes},
  journal = {Proc. IRE},
  volume  = {40},
  number  = {9},
  pages   = {1098--1101},
  month   = sep,
  year    = {1952}
}

@inproceedings{bock2023,
  author    = {B{\"o}ck, B. and Baur, M. and Rizzello, V. and Utschick, W.},
  title     = {Variational inference aided estimation of time varying channels},
  booktitle = {Proc. IEEE Int. Conf. Acoust., Speech Signal Process. (ICASSP)},
  pages     = {1--5},
  year      = {2023}
}

@inproceedings{kingma2014,
  author    = {Kingma, D. P. and Welling, M.},
title = {Auto-encoding variational {Bayes}},
  booktitle = {Proc. Int. Conf. Learn. Represent. (ICLR)},
  year      = {2014}
}

@inproceedings{jacob2018,
  author    = {Jacob, B. and Kligys, S. and Chen, B. and Zhu, M. and Tang, M. and Howard, A. and Adam, H. and Kalenichenko, D.},
  title     = {Quantization and training of neural networks for efficient integer-arithmetic-only inference},
  booktitle = {Proc. IEEE/CVF Conf. Comput. Vis. Pattern Recognit. (CVPR)},
  pages     = {2704--2713},
  year      = {2018}
}

@inproceedings{liu2024kivi,
  author    = {Liu, Z. and Yuan, J. and Jin, H. and Zhong, S. and
               Xu, Z. and Braverman, V. and Chen, B. and Hu, X.},
  title     = {{KIVI}: A tuning-free asymmetric 2bit quantization
               for {KV} cache},
  booktitle = {Proc. Int. Conf. Mach. Learn. (ICML)},
  pages     = {32332--32344},
  year      = {2024}
}

@article{wang2019,
  author  = {Wang, T. and Wen, C.-K. and Jin, S. and Li, G. Y.},
  title   = {Deep learning-based {CSI} feedback approach for
             time-varying massive {MIMO} channels},
  journal = {IEEE Wireless Commun. Lett.},
  volume  = {8},
  number  = {2},
  pages   = {416--419},
  month   = apr,
  year    = {2019}
}

@article{mashhadi2021,
  author  = {Mashhadi, M. B. and Yang, Q. and G{\"u}nd{\"u}z, D.},
  title   = {Distributed deep convolutional compression for
             massive {MIMO} {CSI} feedback},
  journal = {IEEE Trans. Wireless Commun.},
  volume  = {20},
  number  = {4},
  pages   = {2621--2633},
  month   = apr,
  year    = {2021}
}

@inproceedings{yin2019,
  author    = {Yin, P. and Lyu, J. and Zhang, S. and Osher, S.
               and Qi, Y. and Xin, J.},
  title     = {Understanding straight-through estimator in
               training activation quantized neural nets},
  booktitle = {Proc. Int. Conf. Learn. Represent. (ICLR)},
  year      = {2019}
}

@article{jaeckel2014,
  author  = {Jaeckel, S. and Raschkowski, L. and B{\"o}rner, K.
             and Thiele, L.},
  title   = {{QuaDRiGa}: A {3-D} multi-cell channel model with
             time evolution for enabling virtual field trials},
  journal = {IEEE Trans. Antennas Propag.},
  volume  = {62},
  number  = {6},
  pages   = {3242--3256},
  month   = jun,
  year    = {2014}
}

\end{document}